\documentclass[10pt,letterpaper]{article}
\usepackage[T1]{fontenc}
\usepackage[utf8]{inputenc}
\usepackage[letterpaper,margin=1in]{geometry}
\usepackage{lmodern}
\usepackage{amsmath,amssymb}
\usepackage{graphicx,booktabs,tabularx}
\usepackage{algorithm,float}
\usepackage[
    noEnd=true,
    indLines=true,
    spaceRequire=false,
    italicComments=false
]{algpseudocodex}
\usepackage[font=normalsize,labelfont=bf]{caption}
\usepackage[hidelinks]{hyperref}
\algrenewcommand\alglinenumber[1]{\normalsize #1:}
\hypersetup{pageanchor=false}
\usepackage{url}
\usepackage{placeins,needspace}

\usepackage{amsthm,xcolor}
\newtheorem{lemma}{Lemma}
\newtheorem{proposition}{Proposition}
\newtheorem{theorem}{Theorem}

\begin{document}
\begin{titlepage}
\centering
\vspace*{0.65in}
{\LARGE\bfseries GACHA: Adaptive Randomized Neighborhood Search for Clustering Noisy DNA Storage Reads\par}
\vspace{0.45in}
{\normalsize Puru Sharma$^{*,\dagger}$, Hugo Maximus Lim$^{*}$, Zhenhao Gu, Care Greene Lee, \\Quinn Chua, Gary Goh Yipeng, and Weng-Fai Wong\par}
\vspace{0.20in}
{\normalsize National University of Singapore, Singapore\par}
\vspace{0.36in}
\begin{minipage}{\textwidth}
\begin{center}\bfseries Abstract\end{center}
\noindent
Recovering information stored in DNA requires clustering noisy sequencing reads by their originating strands before consensus reconstruction. At archive scale, hundreds of millions of reads must be grouped despite insertion, deletion, and substitution errors, making exhaustive pairwise comparisons infeasible and individual similarity representations susceptible to missed matches. We introduce GACHA, an adaptive randomized clustering algorithm that discovers complementary same-source relationships through repeated, independently randomized similarity orderings. In each pass, GACHA samples representatives from current clusters, constructs error-tolerant multi-strobe keys, and examines only nearby representatives after sorting. A cluster-size-dependent neighborhood budget prioritizes smaller, potentially incomplete clusters, while a cascade of blocked k-mer signatures and thresholded edit-distance verification limits expensive comparisons. Accepted matches are merged through union–find, progressively reducing the search space in subsequent passes. This combination of repeated randomized candidate discovery and size-adaptive agglomeration avoids exhaustive pairwise search and supports efficient GPU parallelization.

Across four real Illumina and Nanopore DNA storage datasets, GACHA achieves median Accuracy(0.95) of at least 0.978 and a 14-fold geometric-mean speedup over the fastest competing method for each dataset. On a synthetic 1 GB retrieval benchmark comprising approximately 370 million reads, it completes the clustering stage in 44 seconds, 762 times faster than the fastest completed baseline, while maintaining at least 99.99\% clustering accuracy. These results demonstrate that adaptive randomized neighborhood search provides an effective algorithmic foundation for accurate, large-scale clustering of noisy DNA reads.
\vspace{0.22in}
\par\noindent\textbf{Code:} \url{https://github.com/prongs1996/gacha/}
\end{minipage}
\vfill
{\normalsize $^*$Joint first author. $^\dagger$Correspondence to: \texttt{puru@u.nus.edu}.\par}
\end{titlepage}
\hypersetup{pageanchor=true}
\pagestyle{empty}
\section{Introduction}
\label{sec:introduction}

DNA-based data storage is a promising medium for long-term archival storage due to its high information density and stability~\cite{church2012next}. Advances in synthesis and sequencing have enabled increasingly large storage demonstrations~\cite{ceze2019molecular,organick2018random}, but efficient retrieval remains a challenge. High-throughput sequencing produces unordered copies of the stored DNA strands, corrupted by insertion, deletion, and substitution errors. Before consensus reconstruction and decoding, these reads must be clustered by their originating strands. Clustering directly affects reconstruction accuracy and can become a major computational bottleneck~\cite{sharma2024dna}.

Clustering noisy DNA reads requires balancing accuracy against computational cost. Exhaustive pairwise comparison is quadratic in the number of reads and infeasible for archives of hundreds of millions of reads. Existing methods reduce comparisons using $q$-gram signature filters~\cite{qgram}, locality-sensitive hashing~\cite{antkowiak:lsh}, specialized similarity indexes~\cite{clover,wang2023duhi}, and approximate sequence representations~\cite{qgram,hsfc}. However, restrictive representations can miss related reads when errors disrupt shared features, while more permissive ones generate large candidate sets that require expensive verification. Missed matches fragment reads from the same source into separate clusters, whereas false matches merge distinct strands and compromise reconstruction. The challenge is to identify enough reliable matches without comparing excessive numbers of read pairs.

A useful observation is that clustering does not require finding every pair of reads from the same strand. It is enough to discover a set of correct matches that connect the reads from each source, without linking distinct sources. Rather than relying on a single similarity representation,
multiple inexpensive randomized views can expose different same-source relationships. As clusters merge, the search adapts to the remaining components instead of repeatedly examining individual reads. Independent randomization provides fresh opportunities to discover previously missed matches, enabling geometric convergence when unresolved fragments retain a positive probability of merging in every pass.

We introduce GACHA, an adaptive randomized neighborhood-search algorithm for clustering noisy DNA storage reads. GACHA alternates between randomized candidate discovery and agglomerative clustering. In each pass, it samples representatives from the current clusters, constructs randomized multi-strobe keys, and compares nearby representatives in the resulting sorted order. A cluster-size-dependent neighborhood budget gives smaller, potentially incomplete clusters a wider search range. Candidate pairs are screened using blocked $k$-mer signatures, with thresholded edit-distance verification reserved for ambiguous cases. Accepted matches are merged through union--find~\cite{tarjan1975efficiency}. Subsequent passes resample representatives and construct new randomized orderings, exposing relationships missed in earlier passes while progressively reducing the search space. These operations can be efficiently parallelized on GPUs.

We evaluate GACHA on four real Illumina and Nanopore DNA storage datasets and synthetic workloads of increasing scale. On the real datasets, GACHA achieves median Accuracy$(0.95)$ of at least 0.978 and a 14-fold geometric-mean speedup over the fastest competing method on each dataset. On a synthetic 1\,GB retrieval benchmark containing approximately 370 million reads, it completes clustering in 44 seconds, a $762\times$ speedup over the fastest completed baseline, while maintaining at least 99.99\% clustering accuracy. Ablations confirm that fresh randomization in every pass is what recovers the clusters, as Accuracy$(0.95)$ falls from 1.0000 to 0.017 with a fixed seed.

Our main contributions are: (i) an adaptive randomized clustering algorithm built on independently randomized multi-strobe orderings, (ii) a cluster-size-dependent neighborhood search with a cascaded verifier, (iii) an analysis showing that independent randomization enables repeated opportunities to recover missed matches, while incorrect merges remain irreversible, and (iv) a GPU implementation evaluated on real and synthetic DNA storage datasets at archive scale.

\section{Problem Formulation and Related Work}
\label{sec:problem_related}

\subsection{Clustering Noisy DNA Storage Reads}

In DNA-based data storage, digital information is encoded into short synthetic DNA strands, and sequencing produces multiple noisy copies of each, with substitutions, insertions, and deletions arising during synthesis, storage, and sequencing. The decoding pipeline clusters reads by their source strands, reconstructs a consensus sequence for each cluster, and recovers the data using strand indices and error-correcting codes. We focus on clustering, where neither the original sequences nor the read-to-strand assignments are known.

Let $S=\{s_1,\ldots,s_{K_0}\}$ denote the $K_0$
designed strands and $R=\{r_1,\ldots,r_n\}$ the
observed reads, treating identical sequences as distinct
read instances. Each read $r_j$ originates from an
unknown strand $s_{z_j}$, where
$z_j\in\{1,\ldots,K_0\}$.
The ground-truth partition is
$\mathcal{C}^*=
\{C_i^*\mid C_i^*\neq\emptyset,\;
i\in\{1,\ldots,K_0\}\}$,
where $C_i^*=\{r_j\in R\mid z_j=i\}$.
We write $K=|\mathcal{C}^*|$ for the number of
nonempty source clusters, which may be smaller than
$K_0$. The goal is to recover a partition
$\hat{\mathcal{C}}$ approximating $\mathcal{C}^*$,
assigning every read to exactly one cluster.
An expected cluster count $m^\star$ may be available.

Clustering errors can either split reads from the same source across multiple clusters or merge reads from different sources, compromising subsequent consensus reconstruction, and exhaustive pairwise comparison requires $O(n^2)$ edit-distance computations. Scalable clustering must therefore identify reliable candidate matches without examining every read pair.

\subsection{Existing Clustering Approaches}

\paragraph{General-purpose sequence clustering.}
General-purpose tools such as CD-HIT~\cite{cdhit}, UCLUST~\cite{uclust}, DNACLUST~\cite{dnaclust}, MeShClust~\cite{meshclust}, and Starcode~\cite{starcode} use greedy representative assignment, alignment-free similarity estimation, or edit-distance-based matching. However, these approaches can be costly at DNA storage scale, where millions of source strands generate hundreds of millions of noisy reads. Greedy centroid methods are also sensitive to read ordering and identity thresholds, potentially fragmenting clusters or merging distinct sources.

\paragraph{DNA-storage-specific clustering.}
Specialized methods reduce comparisons through approximate candidate discovery. Rashtchian et al.~\cite{qgram} combine representative sampling, anchor-based hashing, and blocked $q$-gram filtering, but may miss noisy matches. Clover~\cite{clover} uses tree-based indexing, while locality-sensitive hashing (LSH)~\cite{antkowiak:lsh} trades candidate recall against search cost. GradHC~\cite{gradhc} improves reliability through iterative hash-based refinement, whereas HSFC~\cite{hsfc} uses compact hash sketches and fuzzy clustering. Learning-based methods estimate similarity through sequence embeddings~\cite{guo2022deep,wei2024levenshtein} or raw Nanopore signals~\cite{abraham2024beyond}, but have not demonstrated scalability to hundreds of millions of reads. Across these approaches, efficiently recovering missed matches without generating excessive candidates remains challenging.

\section{The GACHA Algorithm}
\label{sec:method}

\subsection{Algorithm Overview}

GACHA performs multi-pass agglomerative clustering through randomized candidate discovery and cluster merging (Algorithm~\ref{alg:gacha}). Each pass samples cluster representatives, sorts them by randomized multi-strobe keys, and examines nearby pairs using size-adaptive neighborhoods. A cascaded verifier filters candidates before exact edit-distance verification, with accepted matches merged through union--find. Subsequent passes resample representatives and construct fresh orderings to recover previously missed relationships. Building on the agglomerative framework of Rashtchian et al.~\cite{qgram}, GACHA replaces anchor-based hashing with randomized sorted-neighborhood search, introduces cluster-size-dependent budgets, and eliminates signature-only acceptance to prevent irreversible false merges.

\begin{algorithm}[ht]
\caption{GACHA: Adaptive Randomized Clustering}
\label{alg:gacha}
\begin{algorithmic}[1]
\Require Reads $\mathcal{R}=\{r_1,\ldots,r_n\}$;
representatives per cluster $\alpha$; neighborhood constant $X$;
matched-prefix length $P$; thresholds $T,S_{\mathrm{rej}}$;
maximum passes $P_{\max}$; patience $p$;
optional target cluster count $m^\star$
\Ensure Partition $\widehat{\mathcal{C}}$ of $\mathcal{R}$

\If{any threshold is automatic}
    \State $(T,S_{\mathrm{rej}})
    \gets \Call{Calibrate}{\mathcal{R},\alpha,X}$
\EndIf

\State Initialize union--find with one component per read
\State $\mathcal{A}^{(0)}\gets\{1,\ldots,n\}$;
$z\gets0$

\For{$t=0,\ldots,P_{\max}-1$}
    \State $\mathcal{V}_t
    \gets\Call{SampleRepresentatives}{\mathcal{A}^{(t)},\alpha}$

    \ForAll{$r\in\mathcal{V}_t$ \textbf{in parallel}}
        \State $k_t(r)\gets\Call{MultiStrobeKey}{r,t}$
        \State $\displaystyle\kappa_t(r)\gets
        \max\left\{1,
        \left\lfloor\frac{X}{|C_t(r)|}\right\rfloor\right\}$
    \EndFor

    \State $\mathbf{v}_t\gets
    \Call{SortByKey}{\mathcal{V}_t,k_t}$
    \State $U_t\gets0$

    \ForAll{$(r_i,r_j)\in
    \Call{CandidatePairs}{\mathbf{v}_t,k_t,\kappa_t,P}$
    \textbf{in parallel}}
        \If{$\Call{Find}{r_i}\neq\Call{Find}{r_j}$}
            \If{$\Call{Verify}{r_i,r_j,T,S_{\mathrm{rej}}}$}
                \If{$\Call{AtomicUnion}{r_i,r_j}$}
                    \State $\Call{AtomicAdd}{U_t,1}$
                \EndIf
            \EndIf
        \EndIf
    \EndFor

    \State $\mathcal{A}^{(t+1)}
    \gets\Call{UpdateActiveRoots}{\mathcal{A}^{(t)}}$
    \State $z\gets z+1$ if $U_t=0$; otherwise $z\gets0$

    \If{$(p>0\land z\ge p)$
    \textbf{or}
    $(m^\star\text{ specified}\land
    |\mathcal{A}^{(t+1)}|\le m^\star)$}
        \State \textbf{break}
    \EndIf
\EndFor

\State \Return the partition induced by union--find
\end{algorithmic}
\end{algorithm}

\subsection{Agglomerative Clustering and Representative Sampling}

GACHA maintains the clustering with a union--find structure~\cite{tarjan1975efficiency}. At the start of pass $t$ the partition is $\mathcal{C}^{(t)}=\{C_1^{(t)},\ldots,C_{m_t}^{(t)}\}$ with active roots $\mathcal{A}^{(t)}$, $|\mathcal{A}^{(t)}|=m_t$, and initially every read is a singleton. Accepted pairs merge their components, so the clusters are the connected components of the graph of accepted matches. Recovering a source therefore needs only enough correct matches to connect its reads, rather than comparisons between every pair.

In each pass, GACHA samples $\alpha$ representatives from every active component, with $\alpha=1$ by default. Resampling lets different members of a component take part across passes, exposing matches missed by earlier representatives, and pass $t$ processes only $M_t=\alpha m_t$ representatives rather than all $n$ reads, a number that shrinks as components merge.

\subsection{Randomized Multi-Strobe Candidate Generation}

GACHA uses randomized multi-strobe keys to place potentially related reads near one another in a sorted ordering. Inspired by strobemer-based sequence comparison~\cite{sahlin2021effective}, each key combines short subsequences from several regions of a read, and selecting local hash minima~\cite{roberts2004reducing,broder1997resemblance} instead of fixed-position substrings makes these features less sensitive to the small shifts caused by insertions and deletions.

Let $q$ be the strobe length, $L$ the number of nominal strobe locations, $H$ the number selected per key, and $W$ the number of candidate $q$-mer positions examined around each selected location. A read $r$ of length $\ell$ has $a_r=\ell-q+1$ valid $q$-mer starts, and the nominal locations are $p_j(r)=\left\lfloor\frac{(j+1)a_r}{L+1}\right\rfloor$ for $j=0,\ldots,L-1$. In pass $t$, a randomized ordered selection $\pi_t$ chooses $H$ distinct locations, each jittered and clamped to the valid range to give a window $\mathcal{W}_{t,j}(r)$ of at most $W$ positions, and the minimum-hash $q$-mer in the window is selected:
$p^{*}_{t,j}(r)=\arg\min_{p\in\mathcal{W}_{t,j}(r)}h_{t,j}(r[p:p+q])$, with $x_{t,j}(r)=r[p^{*}_{t,j}(r):p^{*}_{t,j}(r)+q]$, where $h_{t,j}$ is a pass-specific hash function. A second hash gives the field $u_{t,j}(r)=\operatorname{MSB}_{b}(g_{t,j}(x_{t,j}(r),j))$, the $b$ most significant bits of the hash of the selected $q$-mer and its nominal location, and the complete key is
$k_t(r)=u_{t,\pi_t(1)}(r)\Vert\allowbreak
\cdots\Vert\allowbreak
u_{t,\pi_t(H)}(r)\Vert\allowbreak\tau_t(r),$
concatenating the selected fields in order with a randomized tie-breaker $\tau_t(r)$.

By default, $q=4$, $L=14$, $H=7$, $W=8$, and $b=8$, so the seven fields occupy 56 bits and the eight-bit tie-breaker completes a 64-bit key that can be efficiently radix-sorted. (See supplement for parameter justification.) Each pass refreshes the representative samples, selected locations and their order, positional jitter, hash functions, and tie-breakers, so reads that are distant in one ordering may become neighbors in another. Two windows agree on a field with a probability that depends only on how many $q$-mers they share, not on the sequences themselves (Lemma~\ref{lem:field}).

\subsection{Size-Adaptive Candidate Neighborhoods}

GACHA sorts the $M_t$ representatives by their keys, yielding the ordered pairs $(k_{(1)},v_{(1)}),\ldots,(k_{(M_t)},v_{(M_t)})$. Like the sorted-neighborhood method for record linkage~\cite{hernandez1995merge}, GACHA examines nearby rows of the sorted order, but rather than using a fixed neighborhood, the search budget of a representative $r$ depends on the size of its component $C_t(r)$ at the start of pass $t$: $\kappa_t(r)=\max\{1,\lfloor X/|C_t(r)|\rfloor\}$, where $X$ is a comparison-budget constant, with default $X=\operatorname{round}(\lambda  n/m^\star)$, with $\lambda=10$, ten times the target-derived mean cluster size, when a target cluster count $m^\star$ is available. Smaller, potentially incomplete components thus receive wider neighborhoods, while larger components are limited and every component keeps a budget of at least one.

Candidates must also share a prefix of their packed strobe fields. Writing $\operatorname{pref}_{P}(k)$ for the first $P$ fields of key $k$, excluding the tie-breaker, the candidate set for pass $t$ is $\mathcal{P}^{(t)}=\bigl\{(v_{(i)},v_{(j)}):1\le i<j\le M_t,\;\operatorname{pref}_{P}(k_{(i)})=\operatorname{pref}_{P}(k_{(j)}),\;j-i\le\max\{\kappa_t(v_{(i)}),\kappa_t(v_{(j)})\}\bigr\}$, with $P=1$ by default. The symmetric rule permits a comparison whenever either endpoint's budget covers the pair, so small components can match nearby larger ones, and since $\kappa_t(r)\le X$, each pass examines at most $M_tX$ pairs before prefix filtering. Candidates are enumerated directly from the sorted order without materializing $\mathcal{P}^{(t)}$.

\subsection{Cascaded Candidate Verification}

Since computing exact edit-distance is expensive, GACHA verifies candidate pairs using blocked $k$-mer signatures first, and only invokes exact edit-distance computation for pairs the signatures do not reject; pairs already in the same component are skipped.

Following Rashtchian et al.~\cite{qgram}, each read is divided into consecutive blocks of about 22 bases, and each block is represented by a 64-bit presence mask $\sigma_b(r)\in\{0,1\}^{64}$ with one bit per 3-mer, which retains coarse positional information and supports efficient bitwise comparison. The signature distance between reads $r_i$ and $r_j$ is $S(r_i,r_j)=\sum_{b=1}^{B}\operatorname{popcount}(\sigma_b(r_i)\oplus\sigma_b(r_j))$, the Hamming distance between their concatenated signatures. A pair is rejected outright when its signature distance reaches a calibrated cutoff $S_{\mathrm{rej}}$; every other pair is verified by an exact edit distance:
\begin{equation}
\operatorname{Verify}(r_i,r_j)
=
\mathbb{I}\bigl[S(r_i,r_j)<S_{\mathrm{rej}}\bigr]\;
\mathbb{I}\bigl[d_E(r_i,r_j)\le T\bigr],
\label{eq:verification}
\end{equation}
where $d_E$ is Levenshtein distance and $T$ is the edit-distance threshold.

Exact verification uses Myers' bit-vector algorithm~\cite{myers1999fast}, rejecting immediately pairs whose length difference exceeds $T$ and terminating early once a lower bound on the distance exceeds $T$. The signature cutoff may reject valid same-source pairs,
reducing the probability of discovering useful connections. Repeated randomization can compensate by exposing alternative pairs between unresolved components, although recovery is not guaranteed if all such connections fail verification (Proposition~\ref{prop:markov}). Unlike the two-threshold signature test of Rashtchian et al.~\cite{qgram}, we deliberately do not accept pairs from signatures alone, since such a merge is permanent and its errors accumulate across passes (Section~\ref{sec:cascade}). Accepted pairs trigger concurrent union--find updates using atomic compare-and-swap.

\subsection{Automatic Calibration}

GACHA supports user-specified thresholds or automatically estimates the edit-distance threshold $T$ and signature rejection cutoff $S_{\mathrm{rej}}$ without ground-truth labels. Calibration uses a pseudo-pass with the same randomized candidate-generation procedure as clustering, collecting up to 400,000 candidate pairs supplemented by uniformly sampled random pairs. Both edit and signature distances are computed for each pair. The threshold $T$ is selected from the valley separating the two modes of the candidate-pair edit-distance distribution, with random pairs providing a reference for between-source distances. The rejection cutoff $S_{\mathrm{rej}}$ is then derived from the signature distances of pairs on either side of $T$, filtering unlikely matches before exact verification.

\subsection{Termination}

Clustering stops when the optional target cluster count $m^\star$ is reached, the maximum number of passes $P_{\max}$ is exhausted, or $p$ consecutive passes produce no successful unions; setting $p=0$ disables the last condition. With $p=100$, a pair whose per-pass merge probability exceeds $0.046$ survives the stop with probability below $0.01$ (Section~\ref{sec:cascade}), so the patience rule alone can end a run that is not stopped at the target count (Section~\ref{sec:unknownk}). The target count is still needed to set the neighborhood width $X=\lambda n/m^\star$, unless the width is given directly. An optional tolerance $\theta$ stops the run once the cluster count is at most $(1+\theta)m^\star$. We use $\theta=0$ except in the 1\,GB experiment ($\theta=10^{-4}$). As shown in Section~\ref{sec:soundness}, stopping at this tolerance guarantees Accuracy$(0.95)\ge 1-\theta$ provided that no false merges occur. The final clusters are the connected components maintained by union--find.

\section{Analysis}
\label{sec:analysis}

A read of source $s_k$ passes through an insertion--deletion--substitution channel with per-base error rate
$\varepsilon$, and $e_r=d_E(r,s_k)$. All randomness of pass $t$ (representatives, strobe locations,
jitter, hashes, tie bits) comes from a fresh seed. Recall that $K$ is the number of nonempty sources. Write
$\mathcal{F}_t$ for the history up to pass $t$.

\subsection{False merges are costly}\label{sec:soundness}

Recall that representatives are the $M_t=\alpha m_t$ reads sampled in pass $t$ (one per component for $\alpha=1$), and they are sorted by their packed key. The \emph{rank gap} between two representatives is the number of positions that separate them in this sorted order. A pair is only examined if its rank gap is at most the neighborhood width $\kappa_t(C)=\max\{1,\lfloor X/|C|\rfloor\}$ of either component, where $X=\lambda n/m^\star$ is the base width (equal to $\lambda n/K$ when the target is exact)
(Section~\ref{sec:cascade}). A pair is \emph{merged directly} in a pass if it is examined, passes the signature test, and has $d_E\le T$.

After pass $t$ the union--find partition is the set of connected components of the accepted pairs,
whatever the order in which GPU threads apply unions. If every accepted pair has $d_E\le T$ and no two
reads of different sources are within $T$, every output cluster lies inside one true cluster, and every
error is a \emph{split}: a source whose accepted pairs do not connect all its reads.

\begin{proposition}[Fresh randomization and irreversible merges]
\label{prop:markov}
Conditional on the current partition and fixed calibration parameters, each pass draws fresh randomness for representative sampling and candidate generation. Consequently, previously missed relationships may be discovered in subsequent passes, whereas accepted merges are irreversible.
\end{proposition}

\emph{Proof:} Each pass independently samples representatives and constructs randomized similarity orderings based on the current partition. Thus, candidate-discovery opportunities are renewed, although their probabilities depend on the current components. However, union--find only merges components and never splits them, so an incorrect merge cannot be reversed.

A decision that can only \emph{lose} an edge may be aggressive, because it can be re-offered on the next pass, but on the other hand, a decision that can \emph{add} an edge must be conservative.

When no false merges occur, every predicted cluster is contained within a true source cluster. If the output contains at most $(1+\theta)m^\star$ clusters with $m^\star=K$, there are at most $\theta K$ excess fragments and consequently at most $\theta K$ fragmented sources. Therefore, Accuracy$(0.95)\ge 1-\theta$ under the no-false-merge assumption. This conditional bound motivates early stopping near the target cluster count, avoiding the potentially expensive recovery of the final fragments. Since the long tail of difficult-to-cluster reads dominates clustering time, this stopping rule can be used to greatly reduce clustering time while still achieving nearly the same accuracy. (e.g., in the 1\,GB experiment, we set $\theta=10^{-4}$)

\subsection{Probability of Pair Being Missed}\label{sec:exposure}

Consider two representatives $x,y$ from distinct fragments $A,B$ of the same source among $M_t$ representatives. Let $S_x,S_y$ be the sets of distinct $q$-mers in their corresponding strobe windows, with Jaccard similarity $J_s=|S_x\cap S_y|/|S_x\cup S_y|$. Each key field $f_s$ is a $b$-bit hash of the minimum-hash $q$-mer in its window.

\begin{lemma}[Field agreement, cf.\ min-wise hashing~\cite{broder1997resemblance}]\label{lem:field}
Under independent uniform hashing,
$\Pr[f_s(x)=f_s(y)\mid S_x,S_y]=J_s+(1-J_s)2^{-b}$.
\end{lemma}
\emph{Proof:} The minimum-hash $q$-mer belongs to $S_x\cap S_y$ with probability $J_s$; otherwise, the independently hashed fields agree with probability $2^{-b}$.

Thus, field agreement depends on the overlap between the windows' $q$-mer sets. Let $D(x,y)$ denote the number of matching leading key fields, with $a_j=\Pr[D\ge j]$ for same-source pairs and $\rho_j=\Pr[D\ge j]$ for different-source pairs. We estimate these probabilities empirically to account for overlapping strobe windows.

\begin{proposition}[Single-pass exposure]
\label{prop:exposure}
Consider representatives $x,y$ of two unresolved
same-source fragments among $M_t$ representatives. Let
$D(x,y)$ denote their number of matching leading key
fields, and let $N_j$ count the other representatives
sharing the first $j$ fields with $x$.

Define
$\mu_j=\mathbb{E}[N_j\mid D(x,y)=j]$. Let $\kappa=\max\{\kappa_t(A),\kappa_t(B)\}$, and
let $\pi_T$ lower-bound the conditional probability
of acceptance whenever $(x,y)$ is examined.
Then
\[
\sigma_t\ge
\pi_T\sum_{j=1}^{H}\Pr[D=j]
\left(1-\frac{\mu_j}{\kappa}\right)^+.
\]
\end{proposition}

The bound depends on the number of representatives sharing sufficiently long key prefixes. In the approximation where unrelated representatives dominate this count and $\rho_j\approx\rho^j$, the prefix length required to control interference grows approximately as $\ln(M/\kappa)/\ln(1/\rho)$. This motivates the heuristic key-capacity estimate $M_t\lesssim\kappa/(2\rho_H)$. For $q=3,W=20$, the estimated capacity is $2\times10^7$ representatives for random references but only $5\times10^5$ for Microsoft Illumina. Increasing to $q=4,W=8$ raises these estimates to $2\times10^{13}$ and $1.3\times10^{11}$, respectively.

\subsection{Justification of pass re-randomization}\label{sec:contraction}

\begin{theorem}[Geometric contraction]
\label{thm:contraction}
Assume that no false merges occur. Fix a source with
$c$ reads, and let $X_t$ denote its number of fragments
after pass $t$, minus one.

Suppose that, conditional on the clustering history,
each unresolved fragment is incident to an accepted
same-source merge in the next pass with probability
at least $\sigma>0$. Then
$
\mathbb{E}[X_{t+1}\mid\mathcal{F}_t]
\le (1-\sigma/2)X_t$, and $
\Pr[\text{source remains split after }t\text{ passes}]
\le(c-1)(1-\sigma/2)^t$.
If the same assumptions hold for all $K$ sources,
all are recovered after
$
t\ge\frac{2}{\sigma}
\ln\frac{n-K}{\delta}$ passes with probability at least $1-\delta$.
\end{theorem}
\emph{Proof:} We bound the expected number of merges in one pass through the exposure graph of the fragments, and then apply the tower rule and a union bound over sources. (See supplementary for full proof.)

Theorem~\ref{thm:contraction} requires a positive lower bound on the conditional merge probability in every pass. Fresh randomization renews candidate-discovery opportunities, but does not by itself establish this bound: exposure depends on the evolving partition, representative sampling, and verification thresholds. Under the stated assumption, these repeated opportunities yield geometric contraction. In contrast, reusing the same random choices can cause clustering to stagnate:

\begin{proposition}[Fixed-seed stagnation]
\label{prop:fixed}
Suppose that every pass reuses the same random choices
and that the pass update is deterministic given the
current partition. If a pass produces no successful
union, all subsequent passes leave the partition
unchanged.
\end{proposition}

\emph{Proof:}
With fixed random choices, representative selection,
key construction, neighborhood search, and verification
depend only on the current partition. A pass without
a successful union leaves that partition unchanged,
so every subsequent pass repeats the same computation.

Repeated randomization provides complementary opportunities for candidate discovery without requiring a proportionally wider neighborhood in every pass. The ablation in Section~\ref{sec:evaluation} confirms that fixed randomization can cause clustering to stagnate.

\subsection{Budget, Stopping, and Verification}\label{sec:cascade}

With $X=\lambda n/m^\star$, the number of candidate
pairs in pass $t$ satisfies $Q_t\le
2\alpha\sum_{C\in\mathcal{C}^{(t)}}\kappa_t(C)
\le 2\alpha Xm_t$.
Thus, the comparison budget scales with the
target-derived mean coverage, while size-adaptive
neighborhoods prioritize smaller, unresolved clusters. By Proposition~\ref{prop:markov}, a pair with conditional per-pass merge probability at least $\sigma$ remains unmerged after $p$ passes with probability at most $e^{-\sigma p}$. For $p=100$, this probability is below $0.01$ when $\sigma\ge0.046$, motivating the patience-based stopping rule.

Verification must distinguish between missed and incorrect matches. Because blocked $k$-mer signatures discard the order within each block, their distances cannot reliably bound edit distance $d_E$. Rejecting a valid pair may delay recovery, as alternative connections can be discovered in later passes. In contrast, an incorrectly accepted pair permanently merges distinct sources, and such errors accumulate across passes. Two-threshold signature tests~\cite{qgram} permit direct acceptance based on signature similarity, but this shortcut saves only 11\% of runtime while reducing accuracy on Stanford Nanopore. GACHA therefore uses signatures only for rejection and verifies every accepted merge with exact edit distance. The rejection filter alone provides a $23\times$ speedup over performing edit-distance verification on every candidate.

The edit-distance threshold $T$ must balance within-source connectivity against false merges. Let $e_{\max}$ be the maximum read error and $D_{\min}$ the minimum distance between distinct source strands. By the triangle inequality, within-source distances are at most $2e_{\max}$, while cross-source distances are at least $D_{\min}-2e_{\max}$. Thus, when $D_{\min}>4e_{\max}$, any $T\in(2e_{\max},D_{\min}-2e_{\max})$ separates the two classes. GACHA estimates this threshold without labels by locating the valley between the modes of the candidate-pair edit-distance histogram. Unlike Otsu's mass-based criterion~\cite{otsu1979threshold}, which fails on one of our 15 datasets, this approach targets the separation between likely within-source and cross-source pairs.

\section{Computational Complexity and GPU Implementation}
\label{sec:complexity}

\subsection{Candidate Complexity and Computational Cost}

Let $m_t$ denote the number of clusters in pass $t$, with $M_t=\alpha m_t$ sampled representatives and $Q_t$ candidate pairs. Since each representative examines at most $X$ positions in the sorted order, $Q_t\le M_tX$. As clusters merge, $m_t$ decreases, progressively reducing the comparison workload. Over $\tau$ passes, the total number of candidate pairs is at most $\alpha Xn\tau$, with at most $n-1$ successful unions overall. Each pass requires key construction and radix sorting for $M_t$ representatives, signature comparisons for $Q_t$ candidates, and Myers' edit-distance verification~\cite{myers1999fast} for the $F_t\le Q_t$ pairs that pass signature filtering. The number of passes depends on the conditional convergence guarantee of Theorem~\ref{thm:contraction}.

\subsection{Parallelization and Memory Efficiency}

GACHA stores DNA at two bits per nucleotide and keeps union--find state on the GPU; sampling, key generation, signatures, neighborhood enumeration and verification run in parallel, keys are sorted with CUB radix sort~\cite{merrill2011high}, and accepted matches trigger atomic compare-and-swap unions.

To limit GPU memory use, GACHA supports full, lean (default), bucketed, and host-sequence modes, which trade memory consumption against additional processing and data movement while using the same clustering rules. The default lean mode processes globally sorted representatives in bounded groups, constructing signatures only for each group and its overlapping neighborhoods.

Complete proofs, additional probabilistic bounds, calibration details, and implementation-level complexity and memory analyses are provided in the Supplementary Material.

\section{Experimental Evaluation}
\label{sec:evaluation}

We evaluate GACHA on real Illumina and Nanopore DNA storage datasets and synthetic workloads containing up to 370 million reads. We assess clustering accuracy, scalability, and runtime, and use ablation studies to isolate the contributions of the main algorithmic components.

\subsection{Datasets, Baselines, and Evaluation Metrics}

\paragraph{Datasets.}
The four real datasets are Microsoft Illumina~\cite{organick2018random}, Stanford Nanopore~\cite{chandak2019overcoming}, Trellis-BMA~\cite{srinivasavaradhan2021trellis} and BlockSem Illumina~\cite{sharma2023efficiently,sharma2024dna}. The robustness and validation studies use 15 datasets: these four, BlockSem Nanopore~\cite{sharma2023efficiently}, four DNAformer Illumina and Nanopore datasets~\cite{bar2025scalable}, and six synthetic sets of up to 100\,MB. The real datasets cover Illumina and Nanopore sequencing, with mean normalized edit-distance error rates ranging from 0.36\% to 9.43\%, and vary in the number of source strands and sequencing coverage.

For scalability experiments, we generate synthetic workloads of 1\,MB to 1\,GB with 120-nucleotide source strands, independent substitution, insertion, and deletion probabilities of 0.013 each, and shifted negative-binomial coverage with mean 10 and minimum one, motivated by the overdispersion observed in real sequencing data~\cite{heckel2019characterization}. The largest dataset contains approximately 37 million source strands and 370 million reads.

\paragraph{Baselines and experimental setup.}
We compare GACHA against five DNA-storage-specific clustering methods: q-grams (the algorithm of Rashtchian et al.~\cite{qgram}), Clover~\cite{clover}, locality-sensitive hashing (LSH)~\cite{antkowiak:lsh}, GradHC~\cite{gradhc}, and HSFC~\cite{hsfc}, and against the general-purpose methods UCLUST~\cite{uclust}, MeShClust~\cite{meshclust}, and Starcode~\cite{starcode}. We use the released baseline implementations with
their documented presets, except where a different published configuration is explicitly specified. Ground-truth labels are not used to select settings for the main comparisons. GACHA uses one fixed configuration on every dataset. All methods receive the same preprocessed reads, ground-truth assignments are not used for tuning, and the known source-strand count is provided when supported.

The baselines ran on an AMD EPYC 9355 server with 1\,TB RAM, and GACHA on one NVIDIA H200 NVL GPU (141\,GB, driver 580.178) in a separate node with two AMD EPYC 9355 CPUs and 1\,TB RAM, compiled with CUDA 12.9 at \texttt{-O3}. GACHA results are medians over three seeds, with the minimum over seeds given where it differs. Over ten seeds the medians on the real datasets are unchanged except on Trellis-BMA, where the median is 0.9703 (0.827 to 0.996). GACHA's time starts once the reads are packed and copied to the GPU and includes calibration; it excludes CUDA initialization, file loading, output serialization and evaluation, as do the baselines' wrapper times, and runs exceeding resource limits are reported as incomplete.

\paragraph{Evaluation metrics.}
Our primary metric is Accuracy$(0.95)$~\cite{qgram}, the fraction of true source clusters for which a pure predicted cluster contains at least 95\% of the source reads. %

Additional dataset statistics, baseline configurations, evaluation metrics, memory measurements, and detailed ablation, calibration, and robustness results are provided in the Supplementary Material.

\subsection{Clustering Accuracy and Runtime on Real Datasets}\label{sec:realresults}

Table~\ref{tab:real_clustering} compares GACHA with existing methods on four real DNA-storage datasets. GACHA achieves median Accuracy$(0.95)\geq 0.9786$ on all four, reaching 1.0000 on three. On Trellis-BMA, accuracy falls to 0.827 in the worst seed because every source has another within 26--30 edits, preventing a single threshold from separating all sources (Section~\ref{sec:cascade}).
A label-derived threshold, set halfway between the 99.9th percentile of same-source and the 0.01st percentile of different-source read distances using the ground truth, raises accuracy to 0.9977.
GACHA is also the fastest method on all four datasets, from 5.7$\times$ faster than UCLUST on BlockSem Illumina (2.14\,s against 12.25\,s) to 108$\times$ faster than q-grams on Microsoft Illumina (1.24\,s against 134.26\,s). On Trellis-BMA, q-grams is more accurate (0.9939 against 0.9786) but ten times slower (2.00\,s against 0.20\,s). Across the four datasets, this is a 14-fold geometric-mean speedup over the fastest completed competitor on each dataset, although GACHA runs on a GPU and the baselines on CPUs.

Several baselines score close to zero on the Nanopore datasets. In almost every case the cause is over-fragmentation under a strict metric rather than a completely failed run: Accuracy$(0.95)$ gives no credit to a source split into several pure clusters, whereas the purity-style metrics used in some of the baseline papers do not penalize splitting. We summarize the mechanism for each method, discuss their performance, and provide the supporting measurements in the Supplementary Material.

\begin{table}[ht]
\centering
\setlength{\tabcolsep}{2.5pt}
\begin{tabular}{@{}lrrrrrrrr@{}}
\toprule
& \multicolumn{2}{c}{Microsoft}
& \multicolumn{2}{c}{Trellis-BMA}
& \multicolumn{2}{c}{BlockSem}
& \multicolumn{2}{c}{Stanford} \\
\cmidrule(lr){2-3}
\cmidrule(lr){4-5}
\cmidrule(lr){6-7}
\cmidrule(l){8-9}
Method
& Acc. & Time (s)
& Acc. & Time (s)
& Acc. & Time (s)
& Acc. & Time (s) \\
\midrule
\textbf{GACHA}
& \textbf{1.0000} & \textbf{1.24}
& 0.9786 & \textbf{0.20}
& \textbf{1.0000} & \textbf{2.14}
& \textbf{1.0000} & \textbf{0.77} \\
Q-grams
& 0.9856 & 134.26
& \textbf{0.9939} & 2.00
& 1.0000 & 46.45
& 0.9836 & 4.92 \\
GradHC
& 0.0199 & 16517.07
& 0.0001 & 126.17
& 1.0000 & 3159.42
& 0.9929 & 390.00 \\
Clover
& 0.0244 & 237.14
& 0.1524 & 4.29
& 0.1506 & 27.65
& 0.0024 & 12.33 \\
LSH
& 0.1570 & 21916.40
& 0.0264 & 163.77
& 0.9565 & 2580.36
& 0.0034 & 494.61 \\
UCLUST
& 0.9999 & 16533.57
& 0.0007 & 5.03
& 1.0000 & 12.25
& 0.0359 & 30.58 \\
MeShClust
& 0.0000 & 1924.69
& 0.0018 & 271.92
& 0.0872 & 3322.73
& 0.0009 & 499.43 \\
HSFC
& 0.0000 & 40015.48
& 0.5675 & 119.91
& \multicolumn{2}{c}{$>12$ hrs}
& 0.0123 & 236.55 \\
Starcode
& \multicolumn{2}{c}{$>12$ hrs}
& 0.0199 & 71.57
& 1.0000 & 83.23
& 0.0005 & 659.09 \\
\bottomrule
\end{tabular}%
\caption{Clustering quality and runtime on four real DNA storage datasets. Acc. denotes Accuracy$(0.95)$ and time is clustering-only seconds. Higher accuracy and lower runtime are better. ``$12+$ hrs'' denotes a run exceeding a twelve-hour limit, with unavailable accuracy. CD-HIT~\cite{cdhit} and DNACLUST~\cite{dnaclust} were also run but are omitted here for space. Baselines were run on a separate 16-thread CPU host with each method's recommended or best-found preset; UCLUST and GradHC were run single-threaded on Microsoft. For GACHA, we take the median over three seeds; the minimum accuracy for Trellis-BMA over seeds is 0.827.}
\label{tab:real_clustering}
\end{table}

\subsection{Scalability to Archive-Scale Workloads}

\begin{figure}[t]
    \centering
    \includegraphics{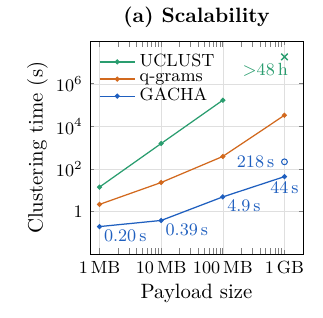}\hfill
    \includegraphics{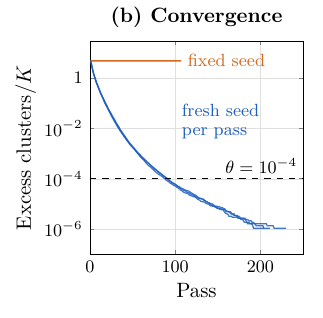}\hfill
    \includegraphics{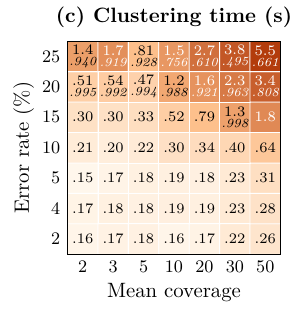}
    \caption{(a) Clustering time as the synthetic payload grows from 1\,MB to 1\,GB, for GACHA, q-grams (9.3\,h at 1\,GB) and UCLUST. The filled GACHA point at 1\,GB stops once the cluster count is within $0.01\%$ of the true count; the open point is the full run, stopped by the patience rule. UCLUST did not finish within 48 hours. (b) Excess clusters, $(\text{clusters}-K)/K$, after each pass on the 100\,MB benchmark, for three runs with a fresh seed in every pass and three with one fixed seed; the dashed line is the $0.01\%$ stopping level. (c) GACHA clustering time in seconds on 10{,}000 synthetic strands of 120 nucleotides, by mean coverage and total error rate (median of three seeds); where median Accuracy$(0.95)$ is below $0.999$ it is printed in italics under the time.}
    \label{fig:scalability}\label{fig:convergence}\label{fig:robustgrid}
\end{figure}

We measure scalability on synthetic workloads from 1\,MB to 1\,GB with fixed strand length, coverage, and error parameters, and compare GACHA with q-grams, the fastest completed DNA-storage-specific baseline at 1\,GB, and UCLUST (Figure~\ref{fig:scalability}a). At 1\,GB, GACHA clusters approximately 370 million reads in 43.9\,s (median of three runs), compared with 33,467.53\,s for q-grams, a $762\times$ speedup, while UCLUST does not finish within 48 hours. This runtime uses a stopping tolerance of $0.01\%$ relative to the target cluster count. The measured Accuracy$(0.95)$ is $0.99990$, consistent with the conditional bound of Section~\ref{sec:soundness} when no false merges occur. A full run, stopped only by the patience rule, takes 218\,s and leaves 3 of the 37 million sources split. Timings exclude input loading and output serialization.

\subsection{Ablation Studies}

We evaluate the contributions of randomized candidate discovery, adaptive agglomeration, and cascaded verification on the 100\,MB negative-binomial benchmark and six additional real and synthetic datasets.

\textbf{Randomized candidate discovery:}
Fresh randomization across passes is essential for convergence. On the 100\,MB benchmark, fixing the random choices reduces Accuracy$(0.95)$ from 1.0000 to 0.0174, while a single pass achieves only 0.0162. The fixed-seed run does not perform any new unions beyond the 8th pass (hence ends automatically at 107 passes) (Figure~\ref{fig:convergence}b), consistent with Proposition~\ref{prop:fixed}. Across six datasets, fixed randomization similarly stalls after 104--108 passes, with Accuracy$(0.95)$ between 0.003 and 0.21. Resampling representatives also improves efficiency: using only component roots preserves accuracy within 0.001 but requires 1.6--6 times more passes and increases runtime by $1.5\times$ in geometric mean.

\textbf{Adaptive agglomeration:}
Replacing the size-adaptive neighborhood with a fixed width matched to its mean comparison budget preserves accuracy under fresh randomization but increases runtime by $1.13\times$ in geometric mean. The effect varies by dataset: fixed widths are faster on high-coverage Nanopore data ($0.62$--$0.73\times$ GACHA's runtime) but $1.3$--$2.3\times$ slower on Microsoft Illumina and synthetic workloads. Under matched verification budgets, conventional alternatives are less effective. Sorting all reads with fresh keys achieves Accuracy$(0.95)$ of 0.9995--0.9997 at width 8 but runs $1.2$--$3.0\times$ slower;
widening the neighborhood to 32 spends the same budget in about four times fewer passes (13--32 instead of 54--145), which shortens runtime but reduces accuracy to 0.980--0.9993, as fewer passes leave fewer fresh draws to resolve the remaining splits.
Uniformly random candidate selection achieves only 0.0005--0.006 accuracy. These results show that representative sampling and size-adaptive neighborhoods concentrate comparisons on unresolved clusters.

\textbf{Cascaded verification:}
Allowing direct acceptance based on signature similarity saves 11\% of runtime but risks irreversible false merges.
On Stanford Nanopore with the label-derived threshold, this shortcut reduces Accuracy$(0.95)$ from 0.9997--1.0000 to 0.983--0.9996, and to 0.973--0.998 when the run is not stopped at the target count, as false accepts keep accumulating.
GACHA therefore verifies every accepted merge using exact edit distance. Conversely, removing the signature rejection filter increases runtime on the 100\,MB benchmark from 4.90\,s to 114.4\,s ($23\times$), demonstrating its importance for efficient verification.

\subsection{Robustness and Parameter Sensitivity}
\label{sec:unknownk}

\paragraph{Target cluster count.}
Although GACHA can run without a target cluster count, the target determines the neighborhood width $X=\lambda n/m^\star$.
We disabled the stop at the target count on all 15 datasets, and on eight of them also misestimated the target by factors of 0.25--4. Accuracy$(0.95)$ stays within 0.001 of the true-target result except on Trellis-BMA, at an overall geometric-mean slowdown of $1.44\times$ without the stop and $1.7$--$3.5\times$ with a misestimated target.
Trellis-BMA is notably sensitive: accuracy falls from 0.979 to 0.478 without the stop, because its calibrated threshold lies above the 28-edit spacing of its sources, so occasional false unions keep the patience counter from ending the run. Its accuracy also falls to 0.015--0.159 with misestimated targets; providing the target count is therefore advisable for challenging datasets and is generally feasible in DNA storage, where the number of designed strands is known.

\paragraph{Coverage and sequencing errors.}
We evaluate 10,000 synthetic strands at mean coverages of 2--50 and total error rates of 2--25\% (Figure~\ref{fig:robustgrid}c). Median Accuracy$(0.95)$ remains at least 0.998 for error rates up to 15\%, but falls to 0.81--0.995 at 20\% and 0.49--0.94 at 25\%. At high error rates, overlapping within-source and between-source edit-distance distributions lead to false merges, which become more frequent as coverage increases. Subsampling real datasets to coverages of 2--10 preserves perfect accuracy on Microsoft, BlockSem, and Stanford, while Trellis-BMA achieves 0.978--0.999.

\paragraph{Threshold calibration.}
The valley-based threshold achieves accuracy within 0.0002 of both the label-derived threshold and Otsu's criterion~\cite{otsu1979threshold} on 12 of 15 datasets. However, Otsu's criterion fails on the 10\,MB synthetic dataset with 10\% error and reduces accuracy by 0.139 on Trellis-BMA. Signature parameters were selected using calibration candidates from four datasets.

\section{Conclusion}
\label{sec:conclusion}

We presented GACHA, a scalable clustering algorithm for noisy DNA storage reads that combines independently randomized neighborhood search, size-adaptive agglomeration, and cascaded verification. Our analysis establishes geometric convergence under a positive lower bound on fragment-merge probability, while experiments demonstrate accurate clustering at archive scale, including 370 million reads in 44 seconds. Nevertheless, performance depends on reliable candidate discovery and distance thresholds, particularly when distinct source strands are highly similar, as observed on Trellis-BMA. Overall, GACHA demonstrates that reducing unnecessary comparisons, rather than merely accelerating them, is key to scalable DNA storage decoding.

\bibliographystyle{myrecomb}
\bibliography{mybib}
\clearpage
\appendix
\setcounter{section}{0}
\setcounter{subsection}{0}
\setcounter{table}{0}
\setcounter{figure}{0}
\setcounter{equation}{0}
\renewcommand{\thesection}{S\arabic{section}}
\renewcommand{\thetable}{S\arabic{table}}
\renewcommand{\thefigure}{S\arabic{figure}}
\renewcommand{\theequation}{S\arabic{equation}}
\setlength{\tabcolsep}{3pt}
\begin{center}
{\Large\bfseries Supplementary Material\par}
\end{center}
\section{Parameter values justifications}
\label{sec:params}

Table~\ref{tab:params} states whether each value is \emph{derived}, shown \emph{insensitive}, or an
\emph{empirical optimum}.

Take the strobe length $q$ and the window $W$ first. Increasing $q$ lowers the same-source shared fraction
$\phi=(1-\varepsilon)^{2q}$ (at $\varepsilon=4\%$: $0.78$ at $q=3$, $0.72$ at $q=4$) but cuts the interloper
 rate $\rho\approx s_W/(2\cdot4^q-s_W)+2^{-b}$, with $s_W=4^q(1-e^{-W/4^q})$ distinct $q$-mers in a window, far more. $\rho=0.159$ at $(q,W)=(3,20)$ against $0.020$ at $(4,8)$. Since
$s_W\approx W$ for $W\ll4^q$, $\rho$ grows linearly with the window, which must still absorb indel drift of a
few bases, so $W$ is as small as accuracy allows. The lower $\rho$ raises key capacity $\kappa/(2\rho_H)$ by
orders of magnitude and makes $q=4$ 19\% faster than $q=3$ over the 15 datasets ($2.3\times$ on Microsoft Illumina). A sweep over $q=5$ and $W\in\{6,12\}$ finds none of them better: $q=5$ is within 1\% in time and no more accurate, and $W=6$ and $W=12$ are 12\% and 9\% slower. The packed key remains 64 bits regardless of $q$, although the auxiliary rank table requires $O(4^q)$ entries. Accuracy on Trellis-BMA and DNAformer Pilot Nanopore varies by about $0.1$ between seeds at the default setting, so here and below we compare settings by the geometric-mean time over the 15 datasets and by accuracy on the others.

The number of fields $H$ and bits $b$ is set by the 64-bit key. The key is one 64-bit radix key: $Hb$ field bits and $64-Hb$ tie bits, with $b=\lfloor56/H\rfloor$ so that at least $8$ tie bits remain ($8$ at $H=7$). %
At $b=8$ the $2^{-b}$ term in Lemma~\ref{lem:field} is $0.004$, about a fifth of $\rho_1$. More bits per field can remove at most this term, while each extra field multiplies $\rho_j$ by about $0.02$, so $H$ matters more than $b$. %
A sweep of $H\in\{4,5,6,8\}$ at $(4,8)$ moves median clustering time by $+3\%$, $+1\%$, $+0.5\%$ and $+6\%$ relative to $H=7$, inside the $0.89$--$1.12$ seed-noise band, and $H=8$ loses $0.046$ Accuracy on Trellis-BMA, so $H=7$ is kept.

The remaining parameters need less discussion.  The scaling $X\propto n/m^\star$ is derived in Section~\ref{sec:cascade} of the main paper; the
constant is flat in accuracy, since $\lambda=5$ and $\lambda=20$ change it on no dataset beyond the seed variation of Trellis-BMA and DNAformer Pilot Nanopore, and $\lambda=10$ is the fastest of the three (the others are $1.09\times$ and $1.21\times$ slower), so it is a robust default. 
We use $p=100$ as a conservative stopping heuristic.
For an unresolved connection whose conditional merge
probability remains at least $\sigma$ in every pass,
the probability of remaining unmerged after $p$
passes is at most $e^{-\sigma p}$. This is a
per-connection bound, not a certificate of global
convergence. The valley constants are noise guards, not
tuned quantities: every dataset gives the same $T$ for any mode factor in $[0.3,0.8]$. A minimum
ambiguous width of $35$ in the reject cutoff matters on the largest dataset: on Microsoft Illumina, widths $0$, $15$ and $70$ are $3.6\times$, $2.2\times$ and $8\times$ slower, and width $0$ loses $0.0016$ Accuracy, while the geometric-mean time over all datasets changes by less than 10\% except for width $70$. Using $L=10$ or $L=20$ locations is $9\%$ or $14\%$ slower than $L=14$, 16 or 33 bases per signature block is $47\%$ or $4\%$ slower than 22, and 4 or 16 tie bits are $1\%$ faster and $14\%$ slower than 8 (supplement). Removing the jitter makes runs $5\%$ slower ($1.4\times$ on Microsoft Illumina). A prefix length of 2 is $9\%$ faster in geometric mean but uneven across datasets ($0.5\times$ to $1.4\times$, slowest on Trellis-BMA), and length 0 is $10\%$ slower. Calibrating on 125{,}000 instead of 500{,}000 pairs is $26\%$ faster, almost entirely on the small datasets where calibration dominates the time ($0.37\times$ on NB5\_1MB, $0.98\times$ on NB5\_100MB), with no change in accuracy beyond seed variation; we keep the larger sample because it makes $T$ less variable. Patience $50$ is $9\%$ faster, but it stops 10 of the 45 runs while merges are still to come, leaving 1 to 252 more clusters than $p=100$.

\begin{table}[ht]
\caption{Every GACHA parameter, its default, and what fixes it.}\label{tab:params}
\centering
\normalsize
\begin{tabular}{@{}llp{9.4cm}@{}}
\toprule
Parameter & Default & Basis \\
\midrule
fresh seed per pass & on & derived: Prop.~\ref{prop:markov}, Thm.~\ref{thm:contraction}, Prop.~\ref{prop:fixed} \\
representatives $\alpha$ & $1$ & empirical default; representative resampling improves efficiency \\
strobe $q$, window $W$ & 4, 8 & derived trade-off in $\rho$; empirical optimum over $q\in\{3,4,5\}$, $W\in\{6,8,12\}$ \\
fields $H$, bits $b$ & 7, 8 & constraint $Hb\le56$ of 64 bits; $H\in\{4,\dots,8\}$ insensitive \\
prefix length $P$ & 1 & necessary condition $j\ge1$ in Prop.~\ref{prop:exposure}; bounds work \\
width $X$, $\lambda$ & $\lambda n/m^\star$, 10 & derived scaling; accuracy flat for $\lambda\in\{5,10,20\}$, $\lambda=10$ fastest \\
size-inverse $\kappa$ &    $\max\{1,\lfloor X/|C|\rfloor\}$ &    allocates wider neighborhoods to smaller components \\
patience $p$ & 100 & motivated by the per-connection miss-probability bound \\
reject cutoff $S_{\mathrm{rej}}$ & calibrated &    reduces verification cost but may reject valid edges \\
accept shortcut & off & derived: errors permanent and accumulate; Accuracy drops \\
threshold $T$ & valley midpoint & derived: max-margin point of the gap; constants insensitive \\
\bottomrule
\end{tabular}
\end{table}

\section{Complete Real-Data Comparison}

These tables report Accuracy$(0.95)$, normalized mutual
information (NMI), pairwise Threat Score (TS), and
clustering-only runtime for the four real datasets.
GACHA results are medians over three seeds using
the main paper's configuration. A dash indicates
that a method did not finish within its time limit.
 Time is each method's own clustering time.
\begin{table}[ht]
\centering
\begin{tabular}{@{}lrrrr@{}}\toprule
Method & Accuracy & NMI & TS & Time (s)\\\midrule
GACHA & 1.0000 & 1.0000 & 1.0000 & 1.24\\
Q-grams & 0.9856 & 0.9997 & 0.9961 & 134.26\\
GradHC & 0.0199 & 0.8556 & 0.0234 & 16517.07\\
Clover & 0.0244 & 0.9447 & 0.3164 & 237.14\\
LSH & 0.1570 & 0.9631 & 0.6113 & 21916.40\\
UCLUST & 0.9999 & 1.0000 & 1.0000 & 16533.57\\
MeShClust & 0.0000 & 0.0173 & 0.0000 & 1924.69\\
HSFC & 0.0000 & 0.8043 & 0.0178 & 40015.48\\
Starcode & -- & -- & -- & $>12$ h\\
CD-HIT & -- & -- & -- & $>12$ h\\
DNACLUST & -- & -- & -- & $>12$ h\\\bottomrule
\end{tabular}
\caption{Microsoft Illumina: 13,119,500 reads from 596,556 designed strands.}
\end{table}
\begin{table}[ht]
\centering
\begin{tabular}{@{}lrrrr@{}}\toprule
Method & Accuracy & NMI & TS & Time (s)\\\midrule
GACHA & 0.9786 & 0.9993 & 0.9857 & 0.20\\
Q-grams & 0.9939 & 0.9998 & 0.9964 & 2.00\\
GradHC & 0.0001 & 0.8934 & 0.1744 & 126.17\\
Clover & 0.1524 & 0.9635 & 0.5971 & 4.29\\
LSH & 0.0264 & 0.9346 & 0.4565 & 163.77\\
UCLUST & 0.0007 & 0.9183 & 0.3453 & 5.03\\
MeShClust & 0.0018 & 0.9018 & 0.2739 & 271.92\\
HSFC & 0.5675 & 0.9888 & 0.8880 & 119.91\\
Starcode & 0.0199 & 0.9471 & 0.6250 & 71.57\\
CD-HIT & 0.6652 & 0.9934 & 0.9425 & 232.59\\
DNACLUST & 0.4232 & 0.9794 & 0.7722 & 186.60\\\bottomrule
\end{tabular}
\caption{Trellis-BMA Nanopore: 269,709 reads; 10,000 designed strands, of which 9,984 have observed reads.}
\end{table}
\begin{table}[ht]
\centering
\begin{tabular}{@{}lrrrr@{}}\toprule
Method & Accuracy & NMI & TS & Time (s)\\\midrule
GACHA & 1.0000 & 1.0000 & 1.0000 & 2.14\\
Q-grams & 1.0000 & 1.0000 & 1.0000 & 46.45\\
GradHC & 1.0000 & 1.0000 & 1.0000 & 3159.42\\
Clover & 0.1506 & 0.9511 & 0.3957 & 27.65\\
LSH & 0.9565 & 0.9970 & 0.9730 & 2580.36\\
UCLUST & 1.0000 & 1.0000 & 1.0000 & 12.25\\
MeShClust & 0.0872 & 0.9340 & 0.3664 & 3322.73\\
HSFC & -- & -- & -- & $>12$ h\\
Starcode & 1.0000 & 1.0000 & 1.0000 & 83.23\\
CD-HIT & 1.0000 & 1.0000 & 1.0000 & 1663.10\\
DNACLUST & 1.0000 & 1.0000 & 1.0000 & 430.92\\\bottomrule
\end{tabular}
\caption{BlockSem Illumina: 6,084,783 reads and 8,805 source strands.}
\end{table}
\begin{table}[ht]
\centering
\begin{tabular}{@{}lrrrr@{}}\toprule
Method & Accuracy & NMI & TS & Time (s)\\\midrule
GACHA & 1.0000 & 1.0000 & 1.0000 & 0.77\\
Q-grams & 0.9836 & 0.9999 & 0.9999 & 4.92\\
GradHC & 0.9929 & 0.9999 & 0.9994 & 390.00\\
Clover & 0.0024 & 0.9006 & 0.2227 & 12.33\\
LSH & 0.0034 & 0.9032 & 0.3257 & 494.61\\
UCLUST & 0.0359 & 0.9090 & 0.3136 & 30.58\\
MeShClust & 0.0009 & 0.8535 & 0.3159 & 499.43\\
HSFC & 0.0123 & 0.9270 & 0.5445 & 236.55\\
Starcode & 0.0005 & 0.8204 & 0.0673 & 659.09\\
CD-HIT & 0.8811 & 0.9958 & 0.9519 & 470.83\\
DNACLUST & 0.0412 & 0.9255 & 0.3872 & 2088.52\\\bottomrule
\end{tabular}
\caption{Stanford Nanopore: 555,428 reads and 7,575 source strands.}
\end{table}
\FloatBarrier
\section{Scalability and Memory Breakdown}
\begin{table}[ht]
\centering
\begin{tabular}{@{}lrrrrrr@{}}\toprule
Payload & Load (s) & Cluster (s) & Write (s) & Reads/s & RAM (GiB) & VRAM (GiB)\\\midrule
1 MB & 0.48 & 0.20 & 0.12 & 1.86 M & 0.34 & 0.58\\
10 MB & 4.65 & 0.39 & 1.56 & 9.62 M & 0.84 & 1.01\\
100 MB & 44.78 & 4.92 & 18.16 & 7.52 M & 6.04 & 5.25\\
1 GB & 457.33 & 43.94 & 260.41 & 8.42 M & 59.38 & 33.98\\\bottomrule
\end{tabular}
\caption{Clustering-only throughput and separately timed loading/output on the H200 benchmark. All columns are medians over three runs (at 1\,GB, the three runs that stop within 0.01\% of the true cluster count). Load is parsing the text file and packing the reads on the host, and write is writing one label per read.}
\end{table}

\FloatBarrier

\FloatBarrier

\FloatBarrier
\section{Ablations with the Final Configuration}
Table~\ref{tab:ablation_final} repeats the 100\,MB ablation with the final configuration (medians over three seeds on the H200). Pair precision is 1.0000 in every row. On six further datasets (Trellis-BMA, Stanford Nanopore, Microsoft Illumina, BlockSem Nanopore, NB5\_10MB and NB5\_10MB\_p10), fixed draws stall after 104 to 108 passes at Accuracy$(0.95)$ 0.003 to 0.21, and root-only representatives keep Accuracy$(0.95)$ within 0.001 of the full method at 1.0 to 1.8 times its clustering time and 1.6 to 6 times as many passes.
\begin{table}[ht]
\centering
\begin{tabular}{@{}lrrrr@{}}\toprule
Variant & Passes & Cluster (s) & Wall (s) & Acc.$(0.95)$\\\midrule
Full GACHA & 246 & 4.90 & 73.4 & 1.0000\\
With accept shortcut & 246 & 4.38 & 73.1 & 1.0000\\
Fixed randomization & 107 & 8.79 & 71.2 & 0.0174\\
Single pass & 1 & 0.61 & 62.8 & 0.0162\\
No reject cutoff & 246 & 114.43 & 184.6 & 1.0000\\\bottomrule
\end{tabular}
\caption{Ablations on the 100\,MB benchmark with the final configuration.}
\label{tab:ablation_final}
\end{table}

\section{Threshold Rules and Proof of Lemma S1}

\subsection{Threshold Separation Conditions}

Let $C_k^*$ denote the observed reads of source
$x_k$, with $e_r=d_E(r,x_k)$. Define
\[
e_{\max}=\max_r e_r,\qquad
e_{\mathrm{clean}}=
\max_k\min_{r\in C_k^*}e_r,
\]
and let
\[
D_{\min}=\min_{k\ne\ell}d_E(x_k,x_\ell).
\]

By the triangle inequality, any two reads
$r,r'$ from the same source satisfy
\[
d_E(r,r')\le e_r+e_{r'}.
\]
In particular, every read is within distance
$e_{\max}+e_{\mathrm{clean}}$ of its source's
cleanest observed read.

For reads $r,u$ from distinct sources,
\[
d_E(r,u)\ge
D_{\min}-e_r-e_u
\ge D_{\min}-2e_{\max}.
\]

Therefore, any threshold satisfying
\[
e_{\max}+e_{\mathrm{clean}}
\le T<D_{\min}-2e_{\max}
\]
connects the reads of each source through
its cleanest read while preventing
cross-source edges. Such a threshold exists
whenever
\[
D_{\min}>3e_{\max}+e_{\mathrm{clean}}.
\]

Since $e_{\mathrm{clean}}\le e_{\max}$,
the simpler sufficient condition
$D_{\min}>4e_{\max}$ used in the
main paper also follows.

On Trellis-BMA every designed source has another within distance exactly 28, so the separation condition fails. Reads of different sources that sort next to each other reach $d_E=21$, below the 99.9th percentile of same-source distances (25).

\section{Per-Pass Work}
A key examines at most $HW$ $q$-mers. Comparing blocked signatures costs $O(B)$ per pair for $B$ blocks, and Myers verification costs $O(\lceil\ell_{\max}/w\rceil\ell_{\max})$ per ambiguous pair for maximum read length $\ell_{\max}$ and word width $w$. Fixed-width radix sort costs $O(M_t)$. With $Q_t$ candidate pairs and $F_t\le Q_t$ of them needing Myers verification, the principal per-pass work is
\[
O\bigl(M_tHWq+M_t+Q_tB+F_t\lceil\ell_{\max}/w\rceil\ell_{\max}\bigr).
\]

\section{Hyper-parameter Validation}
Table~\ref{tab:val} varies one parameter at a time from the final configuration and reports, over the 15 datasets, the geometric-mean ratio of clustering time to the default, the ratio on Microsoft Illumina alone, and the largest drop in median Accuracy$(0.95)$ on any dataset (medians over three seeds). Accuracy on Trellis-BMA and DNAformer Pilot Nanopore varies by about 0.1 between seeds at the default setting, so drops of that size on those two datasets are not significant.
\begin{table}[ht]
\centering
\begin{tabular}{@{}lrrr@{}}\toprule
Setting & Time ratio & Microsoft ratio & Largest drop\\\midrule
fields $H$ 4 & 1.03 & 1.39 & 0.001\\
fields $H$ 5 & 1.01 & 1.30 & 0.008\\
fields $H$ 6 & 1.00 & 1.04 & 0.000\\
fields $H$ 8 & 1.05 & 1.26 & 0.046\\
locations $L$ 10 & 1.09 & 1.28 & 0.052\\
locations $L$ 20 & 1.14 & 1.71 & 0.035\\
patience $p$ 200 & 1.12 & 1.18 & 0.034\\
patience $p$ 50 & 0.91 & 0.89 & 0.000\\
block length 16 & 1.47 & 3.26 & 0.000\\
block length 33 & 1.04 & 1.70 & 0.009\\
calibration pairs 125{,}000 & 0.74 & 0.89 & 0.006\\
jitter span 0 & 1.05 & 1.43 & 0.011\\
$\lambda$ 20 & 1.21 & 1.13 & 0.024\\
$\lambda$ 5 & 1.09 & 1.32 & 0.093\\
min.\ ambiguous width 0 & 0.97 & 3.61 & 0.002\\
min.\ ambiguous width 15 & 0.91 & 2.23 & 0.003\\
min.\ ambiguous width 70$^\ast$ & 2.45 & 7.08 & 0.009\\
prefix length 0 & 1.10 & 0.98 & 0.002\\
prefix length 2 & 0.91 & 1.00 & 0.007\\
$(q,W)$ 3, 8 & 1.23 & 2.34 & 0.021\\
$(q,W)$ 4, 12 & 1.09 & 0.98 & 0.032\\
$(q,W)$ 4, 6 & 1.12 & 1.96 & 0.012\\
$(q,W)$ 5, 8 & 0.99 & 1.18 & 0.019\\
tie bits 16 & 1.14 & 1.25 & 0.044\\
tie bits 4 & 0.99 & 0.98 & 0.000\\
\bottomrule
\end{tabular}
\caption{One-at-a-time parameter variations from the final configuration. Time ratio is the geometric mean over the 15 datasets of the median clustering time divided by the default, so values below one are faster. $^\ast$Two seeds.}
\label{tab:val}
\end{table}

\section{Baselines}
Starcode caps its Levenshtein distance at 8, while two Stanford Nanopore reads of one source differ by about 20 edits, so only 0.9\% of same-source pairs fall within the cap and most reads stay singletons~\cite{starcode}.

UCLUST fragments Stanford Nanopore because a read must be within the identity threshold of one noisy greedy centroid (about 10 sub-clusters per source predicted, 12 measured), consistent with its documented range of roughly 75\% identity and above~\cite{uclust}. On Trellis-BMA it instead merges clusters, since its identity ignores terminal gaps and Trellis strands are staggered copies of each other (49\% of member-to-centroid links join different sources); no single coverage setting works on both datasets.

MeShClust estimates identity from $k$-mer statistics fitted on genomic sequences of 170\,bp to 13\,kb, which is unreliable on noisy 110-nucleotide reads, and the Clover authors report that it cannot cluster DNA storage reads~\cite{clover}. Its alignment mode works but needs 16 to 56 minutes on only 1,000 sources.

Clover fragments the Nanopore datasets (82,092 clusters for 7,575 Stanford sources) and no setting among 38 tried helps, in line with the near-zero scores reported for it on other datasets~\cite{gradhc}.

LSH likewise fragments them (133,014 clusters on Stanford Nanopore), consistent with its near-zero scores in the same benchmark~\cite{gradhc}, and HSFC fragments them as well (99,184 clusters); we found no published benchmark of HSFC to compare against.

GradHC is accurate on Stanford Nanopore (0.9929) but merges clusters on Trellis-BMA (1,949 clusters for 10,000 sources); its code documents no tunable parameters, so we used the defaults. Tuning the failing baselines with the labels does not change the picture (see below): the best UCLUST setting reaches 0.98 on Trellis-BMA but only 0.50 on Stanford Nanopore, and 0.82 there with a setting that drops Trellis-BMA to 0.003; MeShClust needs its alignment mode, which reaches 0.999 on 1,000-source subsets but takes 16 to 56 minutes per subset; and Clover and Starcode stay below 0.17.

\section{Baseline Settings and Provenance}
All baselines ran on one AMD EPYC 9355 host with 16 threads and the same preprocessed reads, through one wrapper per method that records the resolved command line. Each method used one preset on every dataset. Identity-based tools received the identity equivalent to 20 edits on a 110-base read ($0.8182$: CD-HIT \texttt{-c 0.8182 -n 5}, DNACLUST \texttt{-s 0.8182}, UCLUST \texttt{-cluster\_fast -id 0.8182}), Starcode ran connected components at distance 8 (its maximum), and q-grams, Clover, LSH, GradHC, HSFC and MeShClust used the default settings of their released code. On Microsoft Illumina, the recommended q-gram preset gives Accuracy$(0.95)=0$ in 346\,s, so the table reports the more conservative preset of the original paper (0.9856 in 134\,s). UCLUST is single-threaded by design, and GradHC failed with 16 threads on Microsoft Illumina, so both ran with one thread there. The time limit was 12\,h. Times are the wrappers' clustering times, which exclude reading and writing files; the process wall time is larger, for example 20.4\,s against 12.3\,s for UCLUST on BlockSem Illumina. The input files on the baseline host match the SHA-256 of their public releases, %
and the table cells are taken from the run ledger. Ten of the runs (Clover on all four datasets, UCLUST on BlockSem Illumina and Stanford Nanopore, Starcode on BlockSem Illumina, and q-grams with both presets and MeShClust on Microsoft Illumina) were repeated from scratch and reproduce the reported Accuracy$(0.95)$ to within 0.005. The tuned settings in the section on baseline behavior below were chosen with the labels and are reported only to show that the low scores are not an artifact of the preset.

\section{Signature Parameter Grid}
\begin{figure}[ht]
\centering
\includegraphics[width=0.8\linewidth]{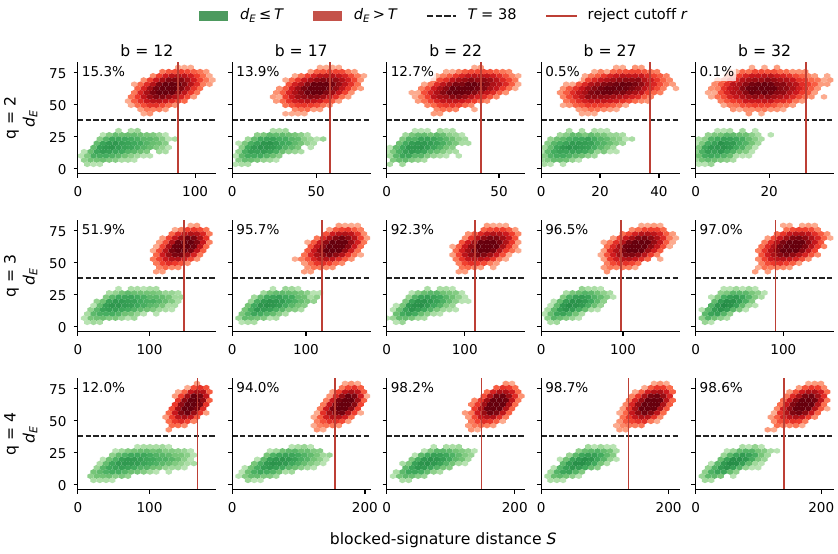}
\caption{Fraction of pass-0 calibration candidates removed by the reject cutoff, over signature $q$ and block length.}
\label{fig:siggrid}
\end{figure}

Figure~\ref{fig:siggrid} shows the grid over signature $q$ and block length, measured on the pass-0 calibration candidates of four datasets with key $(q,W)=(3,20)$ with an exact port of the calibration (three seeds). The quantity that matters is the fraction of candidates the reject cutoff removes before Myers verification. With $q=3$ and 22-base blocks it is 91.5\% on Stanford Nanopore, 96.8\% on Microsoft Illumina, 98.7\% on NB5\_10MB and 98.1\% at 10\% error (medians over seeds). %
$q=2$ is too coarse: with 22-base blocks, 16 bits per block cannot separate same-source from other pairs, and at most 36\% of candidates are rejected. %
$q=4$ gains at most seven points with 22-base blocks (14.7 points with 17-base blocks) but needs 256 bits, four words, per block. With $q=3$, block lengths from 22 to 32 bases form a plateau; 32 is better on Stanford Nanopore (96.4\%) and slightly worse on Microsoft Illumina and at 10\% error, so we keep 22, the block length of Rashtchian et al. Because the cutoff is a maximum over same-source pairs, the rejected fraction varies by up to 25 points between seeds for a fixed setting.

\FloatBarrier
\section{Key Model Against Measurement}
\begin{figure}[ht]
\centering\includegraphics{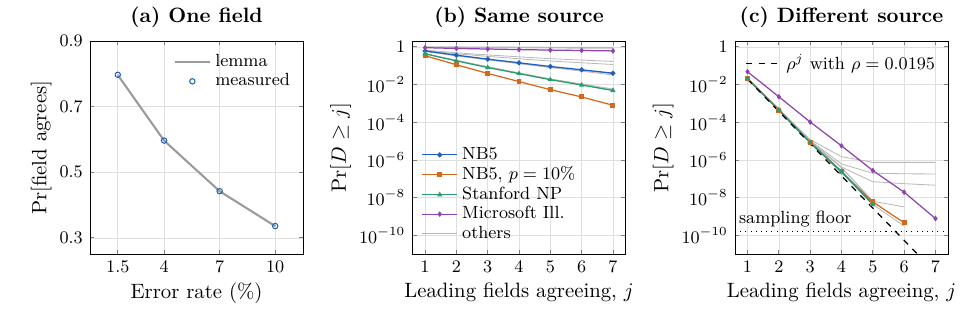}
\caption{Key model against an exact port of the key function at $(q,W)=(4,8)$. (a) Probability that one key field agrees for two reads of the same random 120-base reference, on the synthetic channel: measured (circles) and the field-agreement lemma (line). (b) Same-source $a_j=\Pr[D\ge j]$, the probability that two reads of one source agree on the first $j$ fields, per dataset (sampled pairs over 20 pass seeds). (c) Different-source $\rho_j=\Pr[D\ge j]$, counted over all $6.4\times10^9$ different-source read pairs; dashed: $\rho^j$ with $\rho=0.0195$ from the interloper-rate equation; dotted: one pair in $6.4\times10^9$. Grey curves that level off belong to datasets with few sources, whose sampling floor is higher.}
\label{fig:fields}
\end{figure}

Figure~\ref{fig:fields} compares the key model of the analysis section with an exact port of the key function at $(q,W)=(4,8)$. Panel (a) is the single-field agreement on a synthetic insertion--deletion--substitution channel with random 120-base references: measured $0.798$, $0.597$, $0.442$, $0.336$ against the field-agreement lemma $0.797$, $0.597$, $0.442$, $0.336$ at error rates $1.5$, $4$, $7$ and $10\%$ (largest difference $0.0005$). Panel (c) shows that the measured interloper rate is $\rho_1=0.0205$ to $0.022$ on every dataset except Microsoft Illumina ($0.048$, whose designed prefixes correlate fields of different sources), against $0.0156$ from the first term of the interloper-rate equation and $0.0195$ with the $2^{-b}$ term, and that each further field lowers it by a factor $0.019$ to $0.024$. Panel (b) gives the same-source $a_j$.

\section{Accept Shortcut Diagnosis}
Table~\ref{tab:diag} compares the signature accept shortcut with exact verification of every union, with and without the stop at $K$ clusters, at the label-derived threshold. With the shortcut, wrongly accepted pairs merge sources permanently and accumulate with the number of passes: on Stanford Nanopore Accuracy$(0.95)$ falls
from $0.9997$--$1.0000$ to $0.983$--$0.9996$, and without the stop at $K$ to $0.973$--$0.998$, with up to 1{,}242 passes.
The stop at $K$ therefore hides part of a steady stream of false accepts. On Trellis-BMA the shortcut has no measurable effect, and on the 10\,MB set at 10\% error it lowers Accuracy$(0.95)$ by about $10^{-4}$ with the stop and up to $6\times10^{-4}$ without it.
\begin{table}[ht]
\caption{Accept shortcut and the stop at $K$ clusters, at the label-derived threshold ($T=20$, 39 and 44). Ranges over 3 seeds, run on H100.}\label{tab:diag}
\centering\scriptsize
\resizebox{\linewidth}{!}{\begin{tabular}{@{}llrrrr@{}}
\toprule
Dataset & Variant & passes & time (s) & Acc.$(0.95)$ & pair prec. \\
\midrule
Trellis-BMA & shortcut on, stop at $K$ & 18--19 & 0.28--0.29 & 0.99720--0.99770 & 0.99996--1.00000 \\
Trellis-BMA & shortcut off, stop at $K$ & 19--21 & 0.27--0.31 & 0.99730--0.99770 & 0.99996--1.00000 \\
Trellis-BMA & shortcut on, no stop at $K$ & 141--185 & 0.32--0.50 & 0.99790--0.99820 & 0.99996--1.00000 \\
Trellis-BMA & shortcut off, no stop at $K$ & 141--195 & 0.37--0.40 & 0.99780--0.99810 & 0.99996--1.00000 \\
\midrule
Stanford NP & shortcut on, stop at $K$ & 23--35 & 0.55--1.30 & 0.98271--0.99960 & 0.99084--0.99984 \\
Stanford NP & shortcut off, stop at $K$ & 30--41 & 0.58--1.27 & 0.99974--1.00000 & 0.99958--1.00000 \\
Stanford NP & shortcut on, no stop at $K$ & 141--1242 & 0.83--6.82 & 0.97294--0.99828 & 0.97479--0.99672 \\
Stanford NP & shortcut off, no stop at $K$ & 131--141 & 0.85--1.73 & 0.99974--1.00000 & 0.99958--1.00000 \\
\midrule
NB5\_10MB\_p10 & shortcut on, stop at $K$ & 260--323 & 1.89--2.44 & 0.99982--0.99989 & 0.99989--0.99994 \\
NB5\_10MB\_p10 & shortcut off, stop at $K$ & 298--362 & 2.08--2.80 & 0.99992--0.99995 & 0.99995--0.99998 \\
NB5\_10MB\_p10 & shortcut on, no stop at $K$ & 822--3039 & 3.42--12.78 & 0.99935--0.99988 & 0.99950--0.99991 \\
NB5\_10MB\_p10 & shortcut off, no stop at $K$ & 526--696 & 2.66--3.97 & 0.99992--0.99996 & 0.99995--0.99997 \\
\bottomrule
\end{tabular}}
\end{table}

\FloatBarrier
\section{Coverage and Error Rate}
The main paper shows the median clustering time over mean coverage 2 to 50 and total error rate 2 to 25\%, with the median Accuracy$(0.95)$ printed in every cell where it falls below 0.999. Up to 10\% error every seed of every cell reaches 1.0000. At 15\% error the worst seed is 0.9975 for coverage up to 20 and 0.9919 at coverage 50. At 20 and 25\% error accuracy falls, more at high coverage (median 0.49 to 0.76 at coverage 10 to 50 and 25\% error) than at low coverage (0.940 at coverage 2). The lost accuracy comes from false merges: the number of clusters stays close to the number of sources while pair precision drops to 0.85--0.90, because the valley between same-source and different-source distances closes at these error rates and larger clusters offer more chances for a wrong union.

\FloatBarrier
\section{Datasets}
\begin{table}[ht]
\centering
\setlength{\tabcolsep}{3pt}
\begin{tabular}{@{}lrrrr@{}}
\toprule
Dataset & \# Clusters & Reads & Length & Error (\%) \\
\midrule
\multicolumn{5}{@{}l@{}}{\textbf{Synthetic}} \\

1\,MB & 37,000 & 369,633 & 120 & 3.90 \\
10\,MB & 370,000 & 3,703,411 & 120 & 3.90 \\
100\,MB & 3,700,000 & 37,000,898 & 120 & 3.90 \\
1\,GB & 37,000,000 & 369,989,425 & 120 & 3.90 \\
10\,MB, 7\% error & 370,000 & 3,707,166 & 120 & 7 \\
10\,MB, 10\% error & 370,000 & 3,699,572 & 120 & 10 \\
10\,MB, length 150 & 370,000 & 3,698,516 & 150 & 3.9 \\
\midrule
\multicolumn{5}{@{}l@{}}{\textbf{Real}} \\
Microsoft Illumina & 596,556 & 13,119,500 & 110 & 0.67 \\
Trellis-BMA Nanopore & 10,000 & 269,709 & 110 & 5.77 \\
BlockSem Illumina & 8,805 & 6,084,783 & 110 & 0.36 \\
Stanford Nanopore & 7,575 & 555,428 & 113 & 9.43 \\
BlockSem Nanopore & 8,793 & 1,155,298 & 110 & 8.76 \\
DNAformer Pilot Illumina & 1,000 & 525,087 & 140 & 0.07 \\
DNAformer Test Illumina & 109,944 & 3,183,840 & 140 & 0.12 \\
DNAformer Pilot Nanopore & 1,000 & 753,888 & 140 & 4.07 \\
DNAformer Nanopore & 109,935 & 1,265,618 & 140 & 3.98 \\
\bottomrule
\end{tabular}
\caption{Datasets. Length is the nominal source-strand length in nucleotides. Error is the mean Levenshtein distance from a read to its source, divided by the source length (nominal for the 7\%, 10\% and length-150 synthetic sets). The first four synthetic payloads (NB5\_1MB to NB5\_1GB) form the scalability benchmark; the 15 datasets of the robustness and validation studies are the nine real datasets and the synthetic sets up to 100\,MB. Sources: Microsoft Illumina (Organick et al.), Trellis-BMA (Srinivasavaradhan et al.), BlockSem Illumina and Nanopore (Sharma et al.), Stanford Nanopore (Chandak et al.), and the DNAformer datasets (Bar-Lev et al.); for DNAformer Nanopore we use the first flowcell.}
\label{tab:datasets}
\end{table}
\begin{table}[ht]
\centering
\begin{tabular}{@{}lrrrr@{}}\toprule
Dataset & Acc.$(0.95)$ & Range over seeds & Cluster (s) & Passes\\\midrule
Microsoft Illumina & 1.0000 & 1.0000--1.0000 & 1.24 & 250\\
Trellis-BMA Nanopore & 0.9786 & 0.8269--0.9918 & 0.20 & 14\\
BlockSem Illumina & 1.0000 & 1.0000--1.0000 & 2.14 & 12\\
Stanford Nanopore & 1.0000 & 1.0000--1.0000 & 0.77 & 36\\
BlockSem Nanopore & 1.0000 & 1.0000--1.0000 & 1.01 & 34\\
DNAformer Pilot Illumina & 0.9930 & 0.9930--0.9930 & 0.36 & 107\\
DNAformer Test Illumina & 0.9918 & 0.9918--0.9918 & 0.27 & 9\\
DNAformer Pilot Nanopore & 0.3500 & 0.3110--0.3790 & 2.51 & 1484\\
DNAformer Nanopore & 0.7939 & 0.7820--0.7944 & 1.13 & 1039\\
NB5\_1MB & 1.0000 & 1.0000--1.0000 & 0.20 & 34\\
NB5\_10MB & 1.0000 & 1.0000--1.0000 & 0.39 & 78\\
NB5\_100MB & 1.0000 & 1.0000--1.0000 & 4.92 & 246\\
10\,MB, 7\% error & 1.0000 & 1.0000--1.0000 & 1.20 & 325\\
10\,MB, 10\% error & 1.0000 & 1.0000--1.0000 & 3.04 & 500\\
10\,MB, length 150 & 1.0000 & 1.0000--1.0000 & 0.72 & 173\\\bottomrule
\end{tabular}
\caption{GACHA with the final configuration on all 15 datasets (medians over three seeds on the H200). The two DNAformer Nanopore sets are the hardest: on the pilot set no threshold separates same-source from different-source distances (Table~\ref{tab:threshold}).}
\label{tab:all15}
\end{table}
\FloatBarrier

\FloatBarrier

\section{Candidate Complexity and Computational Cost}
\label{app:complexity}

Let $\mathcal{C}^{(t)}$ denote the partition at the beginning of pass $t$, with $m_t=|\mathcal{C}^{(t)}|$ clusters and $M_t=\alpha m_t$ representatives. Each representative $r$ has a neighborhood budget
\[
\kappa_t(r)=\max\left\{1,\left\lfloor\frac{X}{|C_t(r)|}\right\rfloor\right\}.
\]
Because candidate pairs are examined when either endpoint's neighborhood covers the other, the number of comparisons before prefix filtering satisfies
\[
Q_t\le\min\left\{
M_tX,\;
2\alpha\sum_{C\in\mathcal{C}^{(t)}}\kappa_t(C)
\right\}.
\]
The first bound follows from the maximum rank distance $X$, while the second counts comparisons proposed by each representative in both directions. Prefix filtering can only reduce this count.

The size-adaptive rule allocates approximately $X/|C|$ neighbors per representative for components smaller than $X$, with a minimum budget of one. Thus, larger components generally require fewer proposed comparisons, while smaller fragments receive wider neighborhoods. The symmetric candidate rule may also expose a component to comparisons initiated by its neighbors.

Each successful union reduces the component count by one, giving at most $n-1$ successful unions. Since $m_t\le n$, the total candidate count over $\tau$ passes satisfies
\[
\sum_{t=0}^{\tau-1}Q_t
\le \alpha X\sum_{t=0}^{\tau-1}m_t
\le \alpha Xn\tau.
\]

The principal per-pass operations are key construction for $M_t$ representatives, radix sorting of fixed-width keys, signature comparisons for $Q_t$ candidates, and exact Myers verification for $F_t\le Q_t$ surviving pairs. For fixed-width keys, radix sorting requires linear work in $M_t$. The cost of signature comparison depends on the number of sequence blocks, while edit-distance verification depends on read length and benefits from threshold-based early termination. These bounds exclude the additional costs of union--find maintenance and component updates.

\section{Threshold Rules Compared}
Accuracy$(0.95)$ for the valley rule used by GACHA, the label-derived threshold (main paper, Section~\ref{sec:realresults}), and Otsu's criterion. Datasets on which the rules agree to within 0.0002 are omitted.
\begin{table}[ht]
\centering
\setlength{\tabcolsep}{4pt}
\begin{tabular}{@{}lrrr@{}}
\toprule
Dataset & Valley (no labels) & From labels & Otsu \\
\midrule
Trellis-BMA & 0.9786 & 0.9977 & 0.8395 \\
NB5\_10MB\_p10 & 1.0000 & 0.9999 & 0.0000 \\
DNAformer Pilot Nanopore & 0.3500 & -- & 0.3390 \\
\bottomrule
\end{tabular}
\caption{Accuracy$(0.95)$ under three threshold rules with all other settings equal (median of three seeds). Datasets on which the rules agree to 0.0002 are omitted. No labelled threshold separates the classes of DNAformer Pilot Nanopore.}
\label{tab:threshold}
\end{table}
\FloatBarrier
\section{Baseline Behavior on the Nanopore Datasets}
UCLUST fails for different reasons on the two Nanopore datasets. On Stanford Nanopore it fragments clusters. A read joins a centroid only if its identity exceeds the threshold, and at 9\% read error two reads of the same source differ by about 18\%, so a noisy first centroid rejects most of its siblings. Simulating this greedy rule inside each true cluster predicts 10 sub-clusters per source, and we measure 12. On Trellis-BMA it does the opposite and merges clusters. UCLUST's identity ignores terminal gaps, and Trellis references share 20-mers with other references at offsets that are multiples of 14, so reads from different sources align over a short window at about 90\% identity even though their edit distance is about 36. About 49\% of member-to-centroid links join different sources. %
Requiring 90\% coverage removes the merging (Accuracy$(0.95)=0.98$) but fragments Stanford Nanopore, so no single setting works on both datasets.

Starcode rejects a distance above 8, and the wrapper's requested distance of 20 is therefore capped. The fraction of same-source pairs within distance 8 is 1.000 on BlockSem Illumina, 0.246 on Trellis-BMA, and 0.009 on Stanford Nanopore. With connected components at distance 8, Starcode produces 74,435 clusters on Trellis-BMA (10,000 sources) and 440,762 clusters on Stanford Nanopore (555,428 reads, so about 79\% of reads are singletons). Varying the distance from 2 to 8 and the algorithm (message passing, spheres, connected components) does not raise the score above 0.02 on Trellis-BMA.

For MeShClust, the vendored build used for the main table is MeShClust 1/2, whose command-line options match our wrapper; the current version 3 behaves similarly in $k$-mer mode. On 1,000-source subsets, $k$-mer mode scores 0.0 to 0.07 for identity thresholds from 0.5 to 0.9, while alignment mode with identity 0.8 on Trellis-BMA and 0.7 on Stanford Nanopore scores 0.999 and 1.0 with pair precision 1.0, at 982\,s and 3,380\,s on 8 threads. On the full datasets the best $k$-mer-mode score over six thresholds is 0.0092 on Trellis-BMA and 0.0465 on Stanford Nanopore, with pair precision 0.2 to 0.5. Alignment mode scales roughly quadratically with the number of clusters and was not run on the full datasets.

For Clover, we searched 38 settings per dataset over tree depth (8 to 20), vertical drift (2 to 4), horizontal drift (1 to 6) and the core thresholds. The best scores are 0.164 on Trellis-BMA and 0.003 on Stanford Nanopore, with precision 0.97 to 0.99 and recall 0.23 to 0.61, which is fragmentation. The final clusters are 27,710 on Trellis-BMA and 82,092 on Stanford Nanopore. LSH produces 42,782 and 133,014 clusters, and HSFC 13,814 and 99,184, on the two datasets (10,000 and 7,575 sources). GradHC produces 1,949 clusters on Trellis-BMA (10,000 sources), so its low score there is due to merging, and 7,764 clusters on Stanford Nanopore (7,575 sources).

These explanations were checked against published results where possible. The Clover paper reports high scores for UCLUST (98.5\%) and CD-HIT (99.96\%) on Illumina reads, but with a purity-style metric and with 195,035 and 264,212 clusters for about 10,000 sources, and reports that MeShClust cannot cluster them; the GradHC paper reports scores of 0.0003 and 0 for LSH and 0.0042 for Clover on two of its datasets, and does not benchmark UCLUST, Starcode or MeShClust. All tuned scores in this section use the true labels to choose the parameter.

\FloatBarrier
\section{Proofs of the Exposure Bound and the Contraction Theorem}

\paragraph{Proof of Proposition~\ref{prop:exposure}.}
Consider representatives $x,y$ of two unresolved
same-source fragments, and condition on
$D(x,y)=j\ge1$. Since keys are sorted
lexicographically, every representative between
$x$ and $y$ shares their first $j$ key fields.

Let $N_j$ count the other representatives sharing
this prefix with $x$, and define
\[
\mu_j=\mathbb{E}[N_j\mid D(x,y)=j].
\]
The rank distance between $x$ and $y$ is at most
$N_j+1$. Thus, the pair is examined whenever
$N_j<\kappa$, where
$\kappa=\max\{\kappa_t(A),\kappa_t(B)\}$.

By Markov's inequality,
\[
\Pr[N_j\ge\kappa\mid D=j]
\le\frac{\mu_j}{\kappa},
\]
and consequently,
\[
\Pr[\mathrm{examined}\mid D=j]
\ge
\left(1-\frac{\mu_j}{\kappa}\right)^+.
\]

Let $\pi_T$ lower-bound the conditional probability
of acceptance whenever the pair is examined.
Summing over matching-prefix lengths yields
\[
\sigma_t\ge
\pi_T\sum_{j=1}^{H}\Pr[D=j]
\left(1-\frac{\mu_j}{\kappa}\right)^+.
\]
This establishes Proposition~\ref{prop:exposure} for the default
prefix requirement $P=1$.

\paragraph{Proof of Theorem~\ref{thm:contraction}.}
Let $j=X_t+1$ be the number of fragments of a
source. If $j=1$, the source is already recovered.
Otherwise, construct the graph whose vertices are
the current fragments and whose edges are accepted
same-source merges in the next pass.

Let $N$ be the number of non-isolated vertices.
By assumption, every fragment is incident to an
accepted edge with conditional probability at least
$\sigma$, so
\[
\mathbb{E}[N\mid\mathcal{F}_t]\ge\sigma j.
\]
Each nontrivial connected component contains at
least two vertices. Thus, after the pass, the number
of fragments is at most $j-N/2$, giving
\[
\mathbb{E}[X_{t+1}\mid\mathcal{F}_t]
\le X_t-\frac{\sigma j}{2}
\le(1-\sigma/2)X_t.
\]
Iterating this inequality and applying Markov's
inequality yields the single-source bound.
A union bound over all sources gives the final result.

\FloatBarrier
\section{Robustness Details}
For the unknown-target study, the stop at the target cluster count was disabled on all 15 datasets, and eight datasets were also run with the target misestimated by factors of 0.25, 0.5, 2 and 4, which rescales the neighborhood width $X=\lambda n/m^\star$. The geometric-mean slowdown relative to the true target is 1.44$\times$ with no stop, 3.54$\times$ and 2.59$\times$ for targets of one quarter and one half of the true count, and 2.04$\times$ and 1.72$\times$ for targets of two and four times the true count. For the coverage study, synthetic strands have 120 nucleotides, shifted negative-binomial coverage (dispersion 5, minimum one), and total error rate split equally over substitutions, deletions and insertions. %
Clustering time on the synthetic grid rises from 0.15\,s to 5.5\,s as error and coverage grow. The number of passes grows with error and falls with coverage, from 12 at 2\% error to 299 at 15\% error and coverage 2 and 1{,}647 at 25\% error and coverage 3, since a small cluster offers few reads to sample. Real datasets were thinned independently per read, with truth labels kept and clusters with no surviving read dropped.

\section{Automatic Threshold Calibration}
\label{app:calibration}

GACHA estimates the edit-distance threshold $T$ and signature rejection cutoff $S_{\mathrm{rej}}$ from unlabeled reads when either threshold is not supplied. A calibration pseudo-pass uses the same randomized ordering and neighborhood policy as clustering to collect up to 400,000 candidate pairs, supplemented by one uniformly sampled read pair for every four candidates. Candidate pairs therefore constitute approximately 80\% of the calibration sample. Both Levenshtein and blocked $k$-mer signature distances are computed for each pair.

\paragraph{Edit-distance threshold.}
The threshold $T$ is estimated from the valley separating the likely within-source and between-source modes of the candidate-pair edit-distance histogram. The histogram is smoothed over three bins, and the lower-distance mode $d_0$ is identified below $0.6$ times the median edit distance of uniformly sampled pairs. Starting from $d_0$, the algorithm tracks the running minimum $\mu$ until the histogram exceeds $1.5\mu+0.002h(d_0)$, where $h(d_0)$ is the histogram height at the lower mode. The threshold is set to the midpoint of the valley, defined by consecutive bins whose heights are within $0.002h(d_0)$ of $\mu$. The ratio $\mu/h(d_0)$ indicates the degree of overlap between the two modes.

\paragraph{Signature rejection cutoff.}
Let $s^{+}$ be the maximum signature distance among calibration pairs satisfying $d_E\le T$, and $s^{-}$ the minimum signature distance among pairs with $d_E>T$. The rejection cutoff is
\[
S_{\mathrm{rej}} =
s^{+}+3+
\max\left\{
0,\left\lfloor
\frac{30+s^{-}-s^{+}}{2}
\right\rfloor
\right\}.
\]
This heuristic places the cutoff above the largest signature distance observed among close calibration pairs, allowing an additional margin determined by the separation between the two classes. Unlike the two-threshold approach of~\cite{qgram}, GACHA never accepts a merge based solely on signature similarity. Every candidate passing the rejection filter undergoes exact edit-distance verification.

\paragraph{Implementation details.}
Calibration uses the first candidate pairs discovered by GPU threads, whose execution order may vary between runs. Consequently, the estimated threshold $T$ can differ by one even with the same random seed.

\section{GPU Implementation Details}
GACHA stores DNA using two bits per nucleotide and maintains union--find state on the GPU. Representative sampling, multi-strobe key generation, signature computation, neighborhood enumeration, and candidate verification run in parallel. Representative keys are sorted using CUB radix sort, while accepted matches trigger atomic compare-and-swap union operations. After passes with successful merges, component roots are compressed, sorted, and deduplicated to update the active set. Full mode precomputes blocked signatures for all reads, requiring $O(nB)$ signature words in addition to packed sequences and $O(n)$ component metadata. The default lean mode instead processes globally sorted representatives in bounded groups, constructing signatures only for each group and its overlapping neighborhoods, and verifies candidate pairs directly without materializing the complete candidate set. When the global sorting workspace does not fit in GPU memory, bucketed mode partitions key records using high-order key bits and processes bounded groups while preserving comparisons across group boundaries. Host-sequence mode further reduces GPU memory requirements by storing packed sequences in pinned host memory and transferring the required sequence tiles. All modes use the same clustering rules, trading memory consumption against additional processing and data movement.

\end{document}